\documentclass[aps,prd,reprint,nofootinbib,superscriptaddress,showkeys,showpacs]{revtex4-2}
\usepackage{graphicx}
\usepackage{amsmath,amsfonts,amssymb,bm}
\usepackage[colorlinks=true,linkcolor=blue,citecolor=blue,urlcolor=blue]{hyperref}
\usepackage[caption=false]{subfig}
\hypersetup{
  pdftitle={Neutrino Mass Ordering Without Prior Hypothesis Testing},
  pdfauthor={Jinjing Li and Jianglai Liu}
}

\newcommand{\dmsq}[1]{\Delta m^2_{#1}}
\newcommand{\dmeff}{|\Delta m^2_{{\rm eff}}|}
\newcommand{\dmeffi}{|\Delta m^2_{{\rm eff},i}|}

\begin{document}

\title{Neutrino Mass Ordering Without Prior Hypothesis Testing}

\author{Jinjing Li}
\email{lijinjing@hnu.edu.cn}
\affiliation{School of Physics and Electronics, Hunan Provincial Key Laboratory of High-Energy Scale Physics and Applications, Hunan University, Changsha 410082, China}
\author{Jianglai Liu}
\email{jianglai.liu@sjtu.edu.cn}
\affiliation{State Key Laboratory of Dark Matter Physics, Key Laboratory for Particle Astrophysics and Cosmology (MoE), Shanghai Key Laboratory for Particle Physics and Cosmology, New Cornerstone Science Laboratory, Tsung-Dao Lee Institute and School of Physics \& Astronomy, Shanghai Jiao Tong University, Shanghai 201210, China}

\begin{abstract}
Neutrino oscillation experiments sensitive to the ``atmospheric neutrino mass splitting'' effectively probe different combinations of $\vert{}\dmsq{31}\vert{}$ and $\vert{}\dmsq{32}\vert{}$. Combining global measurements of these parameters enables a direct determination of the neutrino mass ordering (MO), where $\vert{}\dmsq{31}\vert{} > \vert{}\dmsq{32}\vert{}$ indicates the normal ordering (NO) and vice versa for the inverted ordering (IO). In this paper, we combine measurements from JUNO and Daya Bay with accelerator and atmospheric neutrino data without using their internal MO sensitivity. Projected onto the difference $\vert{}\dmsq{31}\vert{}-\vert{}\dmsq{32}\vert{}$, the combined best fit lies 0.32$\sigma$ from NO and 2.69$\sigma$ from IO, indicating a moderate preference for NO. We observe that JUNO plays the dominant role in breaking the degeneracy among the datasets. By recasting published results into two-dimensional constraints free of prior ordering assumptions, this approach isolates the standalone external sensitivity and offers a direct way to visualize the MO.
\end{abstract}

\keywords{neutrino mass ordering, neutrino oscillations, mass-squared splittings, JUNO}
\pacs{14.60.Pq}
\maketitle

\section{Introduction}
The existence of three active neutrino flavors implies three mass eigenstates, with masses denoted as $m_{1}$, $m_{2}$, and $m_{3}$. Neutrino oscillation experiments are primarily sensitive to the magnitudes of the mass-squared splittings, $|\Delta m_{ij}^2| = |m_i^2 - m_j^2|$~\cite{PDG}. The Particle Data Group quotes $\Delta m_{21}^2=(7.60\pm0.17)\times10^{-5}\,\text{eV}^2$ and $|\Delta m_{31}^2| \simeq |\Delta m_{32}^2|$, with $\Delta m_{32}^2=(2.445\pm0.023)\times10^{-3}\,\text{eV}^2$ for normal ordering and $(-2.52\pm0.04)\times10^{-3}\,\text{eV}^2$ for inverted ordering~\cite{PDG}.
These measurements reveal a clear hierarchy in which the mass-squared splitting between $m_1$ and $m_2$ is much smaller than that between $m_1$ (or $m_2$) and $m_3$. Consequently, two possibilities for the neutrino mass ordering (MO) remain viable: $m_1 < m_2 < m_3$, corresponding to the normal ordering (NO), and $m_3 < m_1 < m_2$, corresponding to the inverted ordering (IO). Because oscillation experiments probe mass-squared splittings, the MO translates into two distinct physical relations~\cite{minakata2006}:
\begin{equation}\label{eq:MO}
\begin{aligned}
|\Delta m_{31}^2| - |\Delta m_{32}^2| &= \Delta m_{21}^2 > 0 \quad \text{for NO}, \\
|\Delta m_{31}^2| - |\Delta m_{32}^2| &= -\Delta m_{21}^2 < 0 \quad \text{for IO}.
\end{aligned}
\end{equation}

In principle, an individual neutrino oscillation experiment can determine the MO in two ways: via the Mikheyev--Smirnov--Wolfenstein (MSW) matter effect~\cite{wolfenstein1978,mikheyev1985}, where the forward-scattering potential of electron neutrinos modifies oscillation probabilities depending on the sign of $\Delta m_{31}^2$ (as in accelerator and atmospheric neutrino experiments~\cite{t2k2025,nova2025,t2knova2025,sk}), or by achieving sufficient precision to resolve the difference in oscillation frequencies between $|\Delta m_{31}^2|$ and $|\Delta m_{32}^2|$ (as targeted by JUNO~\cite{petcov2002,zhan2008,li2013,junoyb,juno}). We refer to these standalone capabilities as {\it internal sensitivities}.

On the other hand, combining global measurements of $|\Delta m_{31}^2|$ (or equivalently $|\Delta m_{32}^2|$) provides an additional source of discriminating power that lies outside any single experiment, known as \textit{external sensitivity}~\cite{juno,degouvea2005}. The potential of this mechanism to aid an early MO determination has been discussed in the literature~\cite{blennowschwetz2013,junoice2020,forero2021,pzf,cabrera2022}. The underlying principle is that when comparing global measurements of $|\Delta m_{31}^2|$ under both MO hypotheses, the true ordering is expected to yield greater internal consistency—the source of the ``boosting effect'' forecast for JUNO and long-baseline accelerator experiments~\cite{cabrera2022} and of the ``synergy term'' derived for a joint fit of two experiments~\cite{cerrone2026}.

Global fits to all neutrino oscillation data~\cite{nufit60,nufit61,desalas2021,capozzi2025,bari2026a} determine the MO by combining both internal and external sensitivities. These fits are performed under each MO hypothesis, and the preference for one ordering over the other is quantified by the difference between their minimum $\chi^2$ values ($\Delta\chi^2$)~\cite{qian2012,blennow2014}. However, the complexity of full global analyses makes it challenging to disentangle the internal and external contributions, and the role of individual experiments in internal and external sensitivities is often obscured when only their net contribution to $\Delta\chi^2$ is reported.

In this paper, we aim to elucidate the external sensitivity from a different angle. In principle, the measurement from each experiment can be parameterized in terms of an effective oscillation frequency, expressed as a linear combination of $|\Delta m_{31}^2|$ and $|\Delta m_{32}^2|$, as in vacuum disappearance~\cite{minakata2006,nunokawa2005}. While individual experiments typically report mass-squared splittings conditioned on prior MO hypothesis testing, we recast their published results into constraints in the two-dimensional $(|\Delta m_{31}^2|, |\Delta m_{32}^2|)$ plane. This approach \textit{reframes the MO determination as a parameter estimation problem without prior hypothesis testing}, allowing the combined data to select the ordering directly.\footnote{We note that casting the MO hypothesis test as parameter estimation was previously introduced for single-reactor spectral fits~\cite{capozzi2014,bilenky2017} to access internal sensitivity, whereas our recasting into the $(|\Delta m_{31}^2|, |\Delta m_{32}^2|)$ plane accesses the external sensitivity among different experiments.} Visually, this recasting clarifies the origin of the external sensitivity, highlighting parameter degeneracies across experiments and identifying which datasets break them. We present such an analysis combining reactor, accelerator, and atmospheric neutrino data to illustrate the standalone external constraining power of individual datasets.

\section{Combining External Sensitivities}
In the simplest two-flavor model, the oscillation probability is $P = \sin^2(2\theta) \sin^2\left(\frac{\Delta m^2 L}{4E}\right)$, where $L$ is the baseline and $E$ is the neutrino energy, allowing the mass splitting $\Delta m^2$ to be directly extracted from the oscillation ``frequency'' in $L/E$. Although the full three-flavor framework involves two independent frequencies, near the first atmospheric disappearance minimum an experiment effectively resolves a single dominant frequency~\cite{skle2004,dayabayspectrum2014}. This observable defines an effective mass-squared splitting, $\dmeff$, which is well approximated by
\begin{equation}\label{eq:band}
\dmeff = a|\dmsq{31}| + (1-a)|\dmsq{32}| \,,
\end{equation}
where $a$ is an experiment-dependent coefficient. For example, in vacuum, kilometer-baseline reactor $\bar\nu_e$ disappearance ($\frac{\Delta m_{21}^2 L}{4E} \ll 1$) gives $a_{ee}=\nobreak\cos^2\theta_{12}$~\cite{parke2016}, whereas
for an experiment like JUNO
($\frac{\Delta m_{21}^2 L}{4E} \sim 1$), $a$ becomes an effective parameter averaged over $L/E$, differing from $a_{ee}$. In contrast, long-baseline accelerator $\nu_\mu$ disappearance gives $a_{\mu\mu}=\nobreak\sin^2\theta_{12}\allowbreak{}+\nobreak\sin\theta_{13}\sin(2\theta_{12})\tan\theta_{23}\cos\delta_{\rm CP}\allowbreak{}+\nobreak\mathcal{O}(\sin^2\theta_{13})$~\cite{minakata2006,nunokawa2005}.

Although experiments typically perform full three-flavor fits and do not directly report $\dmeff$, this effective oscillation ``frequency'' remains embedded in each analysis as the primary observable. Consequently, we can re-extract this underlying frequency directly from the values reported under the NO and IO hypotheses. Combining Eqs.~(\ref{eq:MO}) and (\ref{eq:band}), the published results for an experiment $i$ can be approximately recast into
\begin{equation}\label{eq:reconstruct}
\begin{aligned}
\dmeffi &= \frac{1}{2}\left(|\dmsq{31}|_{i,{\rm NO}} + |\dmsq{31}|_{i,{\rm IO}}\right), \\
a_i &= 1 - \frac{|\dmsq{31}|_{i,{\rm NO}} - |\dmsq{31}|_{i,{\rm IO}}}{2\dmsq{21}} \,.
\end{aligned}
\end{equation}
Substituting these expressions into Eq.~(\ref{eq:band}) converts each measurement into a linear constraint in the $(|\dmsq{31}|,\allowbreak |\dmsq{32}|)$ plane, \textit{with both treated as free parameters}.

This analysis incorporates published world data from reactor, accelerator, and atmospheric neutrino experiments on the effective mass-squared splittings, while disregarding the internal MO preference reported by each individual dataset. These measurements are summarized in Table~\ref{tab:1}. For consistency, values originally reported in terms of $|\dmsq{32}|$ are converted to $|\dmsq{31}|$ using the $\dmsq{21}$ value adopted in each respective analysis.
Specifically, we take the published $|\dmsq{31}|_{\rm NO}$ and $|\dmsq{31}|_{\rm IO}$ results from Fig.~5 of JUNO's 207.2-day analysis incorporating the Daya Bay constraint~\cite{juno,dayabay}. For T2K, we use the semi-frequentist $|\dmsq{32}|_{\rm NO}$ and $|\dmsq{31}|_{\rm IO}$ values from Table~5 of Ref.~\cite{t2k2026}. For NOvA, we adopt the $|\dmsq{32}|_{\rm NO}$ and $|\dmsq{32}|_{\rm IO}$ values corresponding to the highest posterior density in the fit with the Daya Bay $\theta_{13}$ constraint from Ref.~\cite{nova2025}. For MINOS/MINOS+ (denoted MINOS+), we use the combined beam and atmospheric results for $|\dmsq{32}|_{\rm NO}$ and $|\dmsq{32}|_{\rm IO}$ from Table~III of Ref.~\cite{minos}. For IceCube DeepCore, we use the published $|\dmsq{32}|_{\rm NO}$~\cite{icecube} and the data-release best fit for $|\dmsq{32}|_{\rm IO}$~\cite{icecubedata}. For KM3NeT/ORCA6, we take $|\dmsq{31}|_{\rm NO}$ from Eq.~(5.2) of Ref.~\cite{orca} and $|\dmsq{31}|_{\rm IO}$ from the associated data release~\cite{orcadata}. Finally, for Super-Kamiokande, we adopt the $|\dmsq{32}|_{\rm NO}$ and $|\dmsq{31}|_{\rm IO}$ values from the ``$\sin^2\theta_{13}$~Constrained'' results in Table~V of Ref.~\cite{sk}.

To test the validity of our linear extraction from published data, we compare the slope parameter $a$ against analytical expectations. Daya Bay's reported mass splittings~\cite{dayabay} yield a value of $a$ within $0.6\%$ of $a_{ee}$, whereas the T2K parameters in Table~2 of Ref.~\cite{t2k2026} give a value within $3.5\%$ of the first-order $a_{\mu\mu}$. Furthermore, in three-flavor matter calculations at the T2K and NOvA baselines, Eq.~(\ref{eq:band}) reproduces the effective splitting to within $0.1\%$ across the first three $\nu_\mu$ disappearance minima between the NO and IO lines, consistent with the small matter shift of the first minimum found by Denton and Parke~\cite{dentonparke2024}.

\begin{table*}[t]
\caption{\label{tab:1}Best-fit values of $|\dmsq{31}|$ under NO and IO and derived $\dmeffi$ (all in $10^{-3}$~eV$^2$), along with the empirical coefficients $a_i$.
Inputs originally reported in terms of $|\dmsq{32}|$ (T2K NO, NOvA, MINOS+, IceCube DeepCore, and Super-Kamiokande NO) are converted to $|\dmsq{31}|$ using the $\dmsq{21}$ value adopted in each respective analysis.}
\begin{ruledtabular}
\begin{tabular}{lcccc}
Experiment & NO $|\dmsq{31}|$ & IO $|\dmsq{31}|$ & $\dmeffi$ & $a_i$ \\
\hline
JUNO~\cite{juno} & $2.509^{+0.027}_{-0.025}$ & $2.482^{+0.026}_{-0.025}$ & $2.496\pm0.026$ & $0.82$ \\
T2K~\cite{t2k2026} & $2.596^{+0.069}_{-0.080}$ & $2.486^{+0.075}_{-0.083}$ & $2.541\pm0.077$ & $0.27$ \\
NOvA~\cite{nova2025} & $2.506^{+0.036}_{-0.034}$ & $2.404^{+0.036}_{-0.036}$ & $2.455\pm0.036$ & $0.32$ \\
MINOS+~\cite{minos} & $2.475^{+0.080}_{-0.090}$ & $2.375^{+0.070}_{-0.080}$ & $2.425\pm0.080$ & $0.33$ \\
\hline
IceCube DeepCore~\cite{icecube,icecubedata} & $2.474^{+0.050}_{-0.040}$ & $2.346^{+0.049}_{-0.048}$ & $2.410\pm0.047$ & $0.15$ \\
KM3NeT/ORCA6~\cite{orca,orcadata} & $2.180^{+0.250}_{-0.350}$ & $2.067^{+0.227}_{-0.352}$ & $2.123\pm0.295$ & $0.25$ \\
Super-Kamiokande~\cite{sk} & $2.475^{+0.070}_{-0.090}$ & $2.400^{+0.060}_{-0.120}$ & $2.438\pm0.085$ & $0.50$ \\
\end{tabular}
\end{ruledtabular}
\end{table*}

\section{Combined Fits}

\begin{figure*}[t]
\centering
\parbox[t]{.49\linewidth}{\subfloat[\label{fig:four-plane}]{\includegraphics[width=\linewidth]{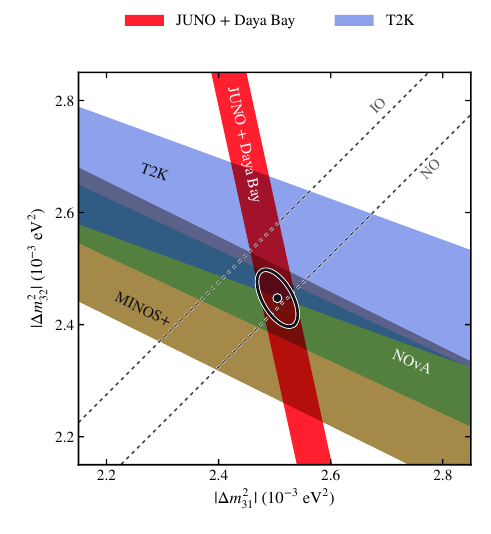}}}\hfill
\parbox[t]{.49\linewidth}{\subfloat[\label{fig:four-x}]{\includegraphics[width=\linewidth]{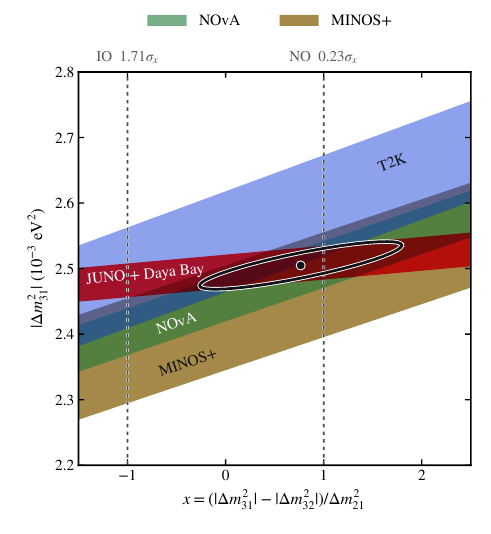}}}
\caption{(a) Shaded bands show the individual $1\sigma$ regions in the $(|\dmsq{31}|,|\dmsq{32}|)$ plane for JUNO~+~Daya~Bay~\cite{juno,dayabay} and the accelerator experiments T2K~\cite{t2k2026}, NOvA~\cite{nova2025}, and MINOS+~\cite{minos}, excluding internal MO sensitivities. Dashed diagonal lines indicate the NO and IO relations from Eq.~(\ref{eq:MO}). The black dot marks the combined best fit. The black ellipse traces the $\Delta\chi^2=1$ contour, whose projections give the marginalized $1\sigma$ intervals. (b) The same fit in the plane with coordinates $x=(|\dmsq{31}|-|\dmsq{32}|)/\dmsq{21}$ and $|\dmsq{31}|$. The NO and IO hypotheses are represented by the vertical lines at $x=+1$ and $x=-1$, respectively.}\label{fig:four}
\end{figure*}

We first combine the JUNO results~\cite{juno} with the accelerator neutrino measurements from T2K~\cite{t2k2026}, NOvA~\cite{nova2025}, and MINOS+~\cite{minos}, projecting the constraints onto the $(|\dmsq{31}|,|\dmsq{32}|)$ plane in Fig.~\ref{fig:four-plane}.
The MO relations in Eq.~(\ref{eq:MO}) are represented by two dashed diagonal lines, with the uncertainty in $\dmsq{21}$ negligible on this scale.
JUNO's narrow band intersects the nearly parallel accelerator bands at a steep angle, effectively breaking the parameter degeneracy.
As a result, the combined best fit (black dot) lies close to the NO line, with the marginalized $1\sigma$ contour (black ellipse) overlapping NO while remaining separated from IO.

To quantify this preference more explicitly, we define $x=(|\dmsq{31}|-|\dmsq{32}|)/\dmsq{21}$. Mapping Fig.~\ref{fig:four-plane} into the $(x,|\dmsq{31}|)$ plane places IO at $x=-1$ and NO at $x=+1$ (Fig.~\ref{fig:four-x}).
Projecting the four-band combined-fit ellipse onto the $x$ axis yields $\hat x=0.77\pm1.03$; thus, the combined best fit lies $0.23$ projected standard deviations from NO and $1.71$ from IO, indicating a moderate preference for NO.

\begin{figure*}[t]
\centering
\parbox[t]{.49\linewidth}{\subfloat[\label{fig:seven-plane}]{\includegraphics[width=\linewidth]{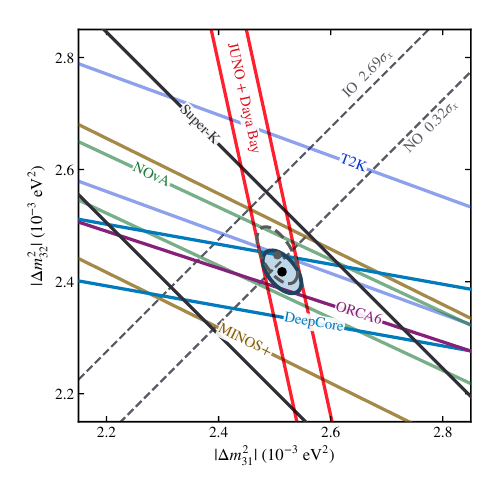}}}\hfill
\parbox[t]{.49\linewidth}{\subfloat[\label{fig:seven-x}]{\includegraphics[width=\linewidth]{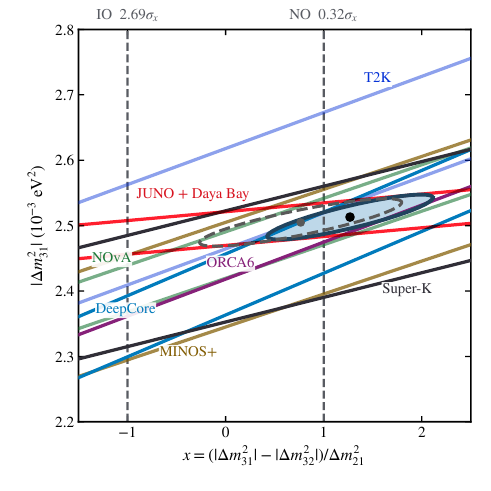}}}
\caption{
Combined fit extending the JUNO~+~Daya~Bay, T2K, NOvA, and MINOS+ results of Fig.~\ref{fig:four} with atmospheric neutrino measurements from IceCube DeepCore~\cite{icecube,icecubedata}, KM3NeT/ORCA6~\cite{orca,orcadata}, and Super-Kamiokande~\cite{sk}. The results are shown in (a) the $(|\dmsq{31}|,|\dmsq{32}|)$ plane and (b) the $(x,|\dmsq{31}|)$ plane, where $x=(|\dmsq{31}|-|\dmsq{32}|)/\dmsq{21}$. Solid lines bound the individual $1\sigma$ bands; the lower edge of the ORCA6 band lies outside both panels. The solid blue and dashed gray ellipses indicate the $\Delta\chi^2=1$ contours around the reactor-accelerator-atmospheric and reactor-accelerator best fits, marked by black and gray dots, respectively.
The labeled distances to IO ($x=-1$) and NO ($x=+1$) are measured along $x$ in units of its seven-band uncertainty.
}\label{fig:seven}
\end{figure*}

In Fig.~\ref{fig:seven}, we include constraints from three atmospheric neutrino experiments: IceCube DeepCore~\cite{icecube,icecubedata}, KM3NeT/ORCA6~\cite{orca,orcadata}, and Super-Kamiokande~\cite{sk}. The combined best fit is $\hat{x} = 1.27 \pm 0.84$, lying $0.32$ ($2.69$) projected standard deviations from NO (IO). Accounting for asymmetric uncertainties in the atmospheric inputs shifts $\hat{x}$ by only $+0.02\sigma$. Compared with the reactor-accelerator fit, all three atmospheric inputs contribute to reducing the uncertainty on $\hat{x}$, whereas the shift in the central value is driven mainly by DeepCore and ORCA6. By contrast, a fit without JUNO yields $\hat{x} = 1.60 \pm 3.33$, further demonstrating how JUNO breaks the degeneracy in the $(|\Delta m^2_{31}|, |\Delta m^2_{32}|)$ plane to resolve the mass ordering when combined with the other experiments.

Alternatively, we evaluate the external MO sensitivity using a standard two-hypothesis test~\cite{machado2026}. Fitting the inputs in Table~\ref{tab:1} under each ordering hypothesis yields $|\dmsq{31}|_{\rm NO} = (2.503 \pm 0.017)\times10^{-3}\,\mathrm{eV}^2$ ($\chi^2 = 3.71$) and $|\dmsq{31}|_{\rm IO} = (2.433 \pm 0.017)\times10^{-3}\,\mathrm{eV}^2$ ($\chi^2 = 11.67$), each with six degrees of freedom. The resulting difference $\Delta\chi^2 = 7.96$ corresponds to a $2.9\sigma$ preference for NO over IO.

\section{Discussion and Conclusions}

In summary, we have presented a simple, visual method to isolate and evaluate the external MO sensitivity of global neutrino oscillation data. By recasting published measurements in terms of effective mass-squared splittings, individual datasets are mapped onto direct constraints in the $(|\dmsq{31}|,|\dmsq{32}|)$ plane free of prior ordering assumptions. In this plane, the nearly parallel accelerator bands constrain one linear combination of the atmospheric splittings, while JUNO's narrow, steeply inclined band cuts across them to break the parameter degeneracy and dominate the external sensitivity. Combining JUNO with accelerator data places the best fit in the $|\dmsq{31}| > |\dmsq{32}|$ region, lying $0.23$ projected standard deviations from NO and $1.71$ from IO. Adding atmospheric neutrino measurements shifts the best fit to $0.32$ and $2.69$ standard deviations from NO and IO, respectively, consistent with a two-hypothesis test that favors NO by $\Delta\chi^2 = 7.96$ ($2.9\sigma$).

Because this approach relies on an effective mass-splitting approximation and does not account for subtle correlations among oscillation parameters or shared systematic uncertainties across similar experiments, it is not intended to replace full global analyses~\cite{nufit60,nufit61,desalas2021,capozzi2025,bari2026a}. Rather, we advocate presenting this parameter-estimation visualization as complementary information alongside comprehensive global fits in future neutrino oscillation studies.

\vskip 3mm
\textit{Data Availability.} All measurements are available in the publications and data releases cited in Table~\ref{tab:1}.

\begin{acknowledgments}
We thank Yizhou Cai, Junting Huang, and Qiyu Yan for insightful discussions. Jianglai Liu is supported by the New Cornerstone Science Foundation. Jinjing Li is supported by the National Natural Science Foundation of China (Grant No.~12305117), the Scientific Research Startup Fund of Hunan University (Grant No.~531118011073), and the Hunan Provincial Major Basic Research Project (Grant No.~2026JC0006).
\end{acknowledgments}

\bibliographystyle{cpl-letter}
\bibliography{references}

\end{document}